\documentclass[journal]{IEEEtai}

\usepackage{algorithm}
\usepackage{algorithmic}

\usepackage[colorlinks,urlcolor=blue,linkcolor=blue,citecolor=blue]{hyperref}
\usepackage{color,array}
\usepackage{graphicx}
\usepackage{amsmath,amssymb}
\usepackage{booktabs}
\usepackage{multirow}
\usepackage{siunitx}

\begin{document}
\raggedbottom
\renewcommand{\dbltopfraction}{0.95}
\renewcommand{\dblfloatpagefraction}{0.9}
\setcounter{dbltopnumber}{3}

\title{LatentAttack: A Black-Box Framework for Audio Watermark Removal in Neural Codec Latent Spaces}

\author{Xincong Zhong, Shengyao Wang, Lingfeng Yao, Yihang Bao, Miao Pan, and Jiang Liu
\thanks{Xincong Zhong, Shengyao Wang, Yihang Bao, and Jiang Liu are with Waseda University, Tokyo, Japan.}
\thanks{Lingfeng Yao and Miao Pan are with the University of Houston, Houston, TX, USA.}
\thanks{(Corresponding author: Jiang Liu.)}}

\markboth{Preprint}
{Zhong \MakeLowercase{\textit{et al.}}: A Framework for Audio Watermark Removal in Neural Codec Latent Spaces}

\maketitle

\begin{abstract}
Audio watermarking, now widely used to label and trace AI-generated speech,
faces a threat that has gradually shifted from signal-level distortion to neural
re-synthesis. To withstand re-synthesis, a growing number
of schemes couple the watermark to the latent space of a neural audio codec,
thereby exposing a more accessible attack direction. We
propose LatentAttack, a watermark removal framework built on a neural audio
codec. A generator trained on pairs of clean and watermarked speech produced
with the watermark embedder predicts the watermark residual in the latent space
of the codec, and the residual is subtracted before decoding. In a black-box
setting without access to the detector, LatentAttack removes seven publicly
released state-of-the-art watermarks while keeping speech quality and content
preservation competitive with existing intentional removal attacks. We call on
designers of future watermarks to include this attack in their security
evaluation to ensure the reliability of their schemes in real-world deployment.
Code and demos are available at \url{https://latentattack.github.io/latentattack-demo/}.
\end{abstract}

\begin{IEEEImpStatement}
As synthetic speech becomes indistinguishable from real recordings, audio
watermarking is being adopted as the line of defence that keeps AI-generated
speech identifiable. That defence rests on the assumption that a watermark robust
to everyday distortion cannot be deliberately stripped away. This paper shows
the assumption does not hold. An attacker needs access only to a watermark's publicly released
embedder to remove today's strongest audio watermarks in
the latent space of a neural audio codec while preserving perceptual quality. As
a result, watermark-based provenance cannot yet be fully trusted where it matters
most, such as in law enforcement, content moderation and regulatory compliance.
Practitioners and policymakers should not treat current watermarks as a
sufficient safeguard, and researchers should evaluate future schemes against such latent-space removal attacks before deployment.
\end{IEEEImpStatement}


\begin{figure*}[t]
\centering
\includegraphics[width=\textwidth]{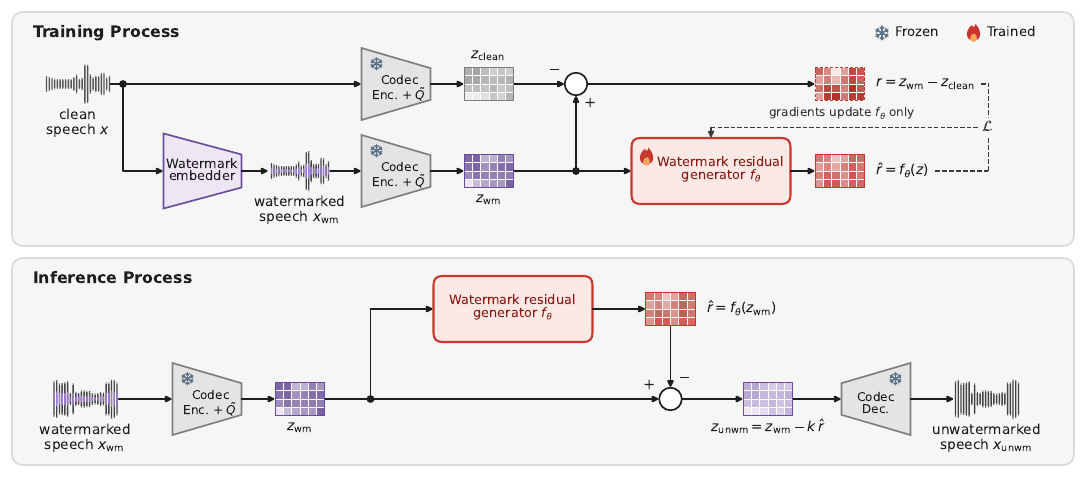}
\caption{The LatentAttack framework. \textbf{Training process:} The watermark embedder
turns clean speech into clean/watermarked pairs. The frozen codec encoder $E$
followed by $\tilde Q$, the codec's quantiser without codebook lookup, maps each
pair to $z_{\mathrm{clean}}$ and $z_{\mathrm{wm}}$, whose difference $r$ is the
regression target. \textbf{Inference process:} The
frozen encoder maps the watermarked speech to $z_{\mathrm{wm}}$, the generator
predicts the residual $\hat{r}$, and the frozen decoder reconstructs the
unwatermarked speech $x_{\mathrm{unwm}}$ from
$z_{\mathrm{unwm}} = z_{\mathrm{wm}} - k\,\hat{r}$.}
\label{fig:overview}
\end{figure*}

\begin{figure}[t]
\centering
\includegraphics{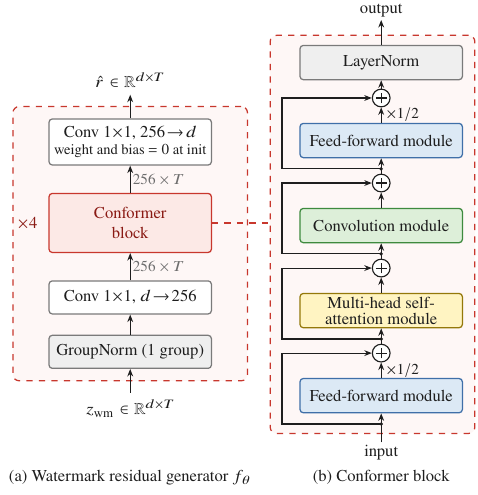}
\caption{(a) The watermark residual generator: it maps a codec latent
$z_{\mathrm{wm}}$ with $d$ channels and $T$ frames to a residual prediction
$\hat r$ of the same shape; $d$ is set by the codec. (b) One Conformer block~\cite{gulati2020conformer}: two
feed-forward modules, multi-head self-attention, a convolution module and a
LayerNorm.}
\label{fig:generator}
\end{figure}

\section{Introduction}
\label{sec:intro}
Recently, people have often struggled to tell by ear alone whether a recorded voice comes
from a human speaker or a speech generation system such as
Moshi~\cite{defossez2024moshi}, MOSS-TTS~\cite{gong2026mosstts},
Qwen3-TTS~\cite{hu2026qwen3tts} or Fish~Audio~S2~\cite{liao2026fishs2}. These
systems make virtual assistants and video dubbing sound more natural, but they
also make it easier for criminals to impersonate others in phone scams or to
fabricate recordings. To mitigate this risk, providers of speech generation
services typically use an audio watermark, an imperceptible signal that
identifies the source of the speech, for source tracing and copyright
protection~\cite{liu2024audiomarkbench}.

Audio watermarks often remain detectable after speech is compressed,
resampled, filtered or mixed with
noise~\cite{liu2024audiomarkbench,sanroman2024audioseal,chen2023wavmark,liu2024timbre,perth,li2026alignmark,li2025voicemark,wu2026neumark}.
However, a watermark that withstands these common distortions may still be
intentionally removed by an attacker. Adversarial optimisation attacks, for
example, use feedback from the detector to find small perturbations sufficient
to disrupt watermark
detection~\cite{liu2024audiomarkbench,chen2020hsja,andriushchenko2020square,madry2018robust,kurakin2017physical,ding2026adaptive}.
There are also attacks that do not query the watermark scheme: an attacker can
embed a mixture of other watermarks in the audio to overwrite the original
one~\cite{yao2026overwriting}, or use a neural audio codec to remove
it~\cite{oreilly2025shallow,rawbench2025,zhong2026enhancement}. Voice conversion can remove the watermark
at the cost of degraded speaker identity~\cite{ozer2026selfvc}. Diffusion-based methods instead add
noise to the mel spectrogram or its latent representation and denoise the
result before re-synthesising the waveform~\cite{differase2026}.

Another class of attacks seeks to recover clean speech from watermarked
speech. A common approach is to train a speech enhancement model on pairs of
clean and watermarked
recordings~\cite{lopez2024enhancement,hu2020dccrn,gomez2026se}.
Other methods combine waveform and spectrogram features to estimate clean
speech~\cite{harmonicattack2025}, or estimate the spectral traces of the
watermark and remove them from the watermarked
speech~\cite{ding2026sweepmark,fragile2026}.

To improve robustness to neural re-synthesis and intentional removal
attacks, a growing number of
schemes embed the watermark in semantic, speaker-specific or other features
extracted by a neural audio
encoder~\cite{li2026alignmark,li2025voicemark,wu2026neumark,deltamark2026,hu2026codecinternal},
because disrupting these features is more costly for the attacker.
Since a watermark can be embedded in the latent space of an encoder, can it
also be estimated in that of an encoder chosen by the attacker? If
so, the attacker could subtract the estimate and remove the watermark without
querying the detector while preserving speech quality.

To answer this question, we propose a framework that
removes watermarks in the continuous latent space of a neural audio codec.
It uses a watermark residual generator to estimate the watermark, then
subtracts the estimate and decodes the result into
unwatermarked audio.

In summary, the contributions of our research are as follows:
\begin{itemize}\setlength{\itemsep}{1pt}
\item We propose LatentAttack, which removes publicly released
state-of-the-art watermarks while preserving speech quality and content.
\item We show that LatentAttack generalises to speech in multiple languages
and operates in the latent spaces of several neural audio codecs.
\item We comprehensively evaluate the robustness of seven state-of-the-art
watermarks to
signal-level attacks, neural re-synthesis and intentional removal attacks. The
evaluation covers both detection and attribution and provides a reference for
future watermarking research.
\end{itemize}

\section{Related Work}
\label{sec:related}

\subsection{Audio Watermarking}
\label{sec:related:wm}
Audio watermarking methods can be broadly classified by whether they embed the
watermark with digital signal processing (DSP) rules or deep neural networks
(DNNs)~\cite{gomez2026se}.
DSP-based methods modify a predefined signal feature, such as the delay of a
weak echo~\cite{lin2015echo}, discrete cosine transform
coefficients~\cite{hu2015dct,natgunanathan2017patchwork}, the ratio of
their singular values~\cite{zhao2021fsvc} or the $\ell_2$ norm of coefficients
obtained by successive wavelet and cosine transforms~\cite{saadi2019norm}.

DNN-based methods, commonly referred to as neural watermarking, often train the
embedder and detector jointly under simulated distortions; they generally preserve speech quality better and are more robust
to signal-level attacks~\cite{oreilly2025shallow}. WavMark~\cite{chen2023wavmark} embeds a
message and a synchronisation pattern in the spectrogram with an invertible
network, and Timbre Watermarking~\cite{liu2024timbre} embeds the message in the
magnitude spectrogram to preserve it through voice cloning.
AudioSeal~\cite{sanroman2024audioseal} adds a learned perturbation to the
waveform, SilentCipher~\cite{singh2024silentcipher} embeds a message in the
low-frequency region of the magnitude spectrogram under psychoacoustic masking,
and Perth~\cite{perth} uses perceptual masking to hide a zero-bit watermark.
Early evaluations of the above schemes focused on signal-level
attacks~\cite{chen2023wavmark,sanroman2024audioseal}.

Later studies showed that
re-synthesis by neural codecs, vocoders and enhancement models can preserve the
content while suppressing the waveform or spectral details that carry the
watermark~\cite{oreilly2025shallow,rawbench2025,li2026alignmark,gomez2026se}.
Recent methods therefore embed the message in latent features that speech
codecs tend to preserve~\cite{deltamark2026,hu2026codecinternal}.
VoiceMark~\cite{li2025voicemark} and NeuMark~\cite{wu2026neumark} use
cross-attention to embed messages in the residual vector quantisation (RVQ)
layers of SpeechTokenizer~\cite{zhang2024speechtokenizer}. Specifically, VoiceMark targets
the speaker-specific representations in layers~2--8 to survive zero-shot voice
cloning, and NeuMark distributes the message across all eight layers to survive
codec re-synthesis.
AlignMark~\cite{li2026alignmark} bypasses quantisation, embeds the message in
SpeechTokenizer's continuous encoder output, decodes the modified features into
a pseudo-speech watermark and combines its spectrogram with that of the
original speech using learned time--frequency weights.
LambdaMark~\cite{li2026lambdamark} perturbs the frame-level features of the
Dasheng encoder~\cite{dinkel2024dasheng} and synthesises audio from them. The
cross-codec variant of Latent-Mark~\cite{chen2026latentmark} optimises a single
waveform to shift the latents of several surrogate codecs, embedding a zero-bit
watermark that can survive compression by codecs unseen during optimisation.

\subsection{Audio Watermark Removal}
\label{sec:related:attacks}

We group existing audio watermark removal attacks into four categories:

\emph{Adversarial optimisation.}
These attacks optimise a perturbation using feedback from a watermark
detector. AudioMarkBench~\cite{liu2024audiomarkbench} adapted the
decision-based HopSkipJumpAttack~\cite{chen2020hsja} and the score-based
Square Attack~\cite{andriushchenko2020square} to audio, alongside the white-box
projected gradient descent~\cite{madry2018robust} and iterative fast gradient
sign method~\cite{kurakin2017physical}. Ding et al.~\cite{ding2026adaptive}
studied adaptive attacks that use the detector's output probabilities without knowledge of
the embedded message.

\emph{Watermark overwriting.}
Yao et al.~\cite{yao2026overwriting} overwrite the original watermark by
embedding a mixture of other publicly available watermarks into the audio.

\emph{Neural re-synthesis.}
Re-synthesising speech with a pretrained neural model has proven an effective
removal attack that needs neither the embedder nor the detector.
O'Reilly et al.~\cite{oreilly2025shallow} removed watermarks with off-the-shelf
neural codecs, vocoders and denoisers, and \cite{rawbench2025} found
neural codecs to be the most damaging distortion it tested, even for schemes
trained against them. {\"O}zer et al.~\cite{ozer2026selfvc} then showed that
self voice conversion, which maps speech to the same speaker through a voice
conversion model, drives bit extraction to chance for all five schemes they
tested. DiffErase~\cite{differase2026} first adds partial noise to the mel
spectrogram or its latent representation, then denoises it with a pretrained
diffusion model, and finally re-synthesises the waveform with a neural vocoder. Zhong et al.~\cite{zhong2026enhancement} compared
discriminative and generative speech enhancement after adding Gaussian noise,
and found that generative enhancement was particularly effective at suppressing
watermarks when it reconstructed the harmonic structure of speech.

\emph{Estimation-based removal.}
Some methods use paired clean and watermarked recordings to estimate the
clean speech or the watermark itself. L{\'o}pez-L{\'o}pez et al.~\cite{lopez2024enhancement}
trained the DCCRN speech enhancement network~\cite{hu2020dccrn} on such pairs.
Gomez et al.~\cite{gomez2026se} first identified the watermarking scheme with a
trained classifier and then removed the watermark with a speech enhancement
network trained on that scheme's pairs.
HarmonicAttack~\cite{harmonicattack2025} combines waveform and spectrogram
features to estimate clean audio. SweepMark~\cite{ding2026sweepmark} learns to
identify spectral artefacts from synthetic examples. Kumara~\cite{fragile2026} estimated a spectral template of the watermark and
subtracted it from the short-time Fourier transform (STFT) magnitude of the
watermarked speech.

\section{Methodology}
\label{sec:method}

\subsection{Motivation}
\label{sec:method:motivation}
A growing number of watermarking studies now include neural re-synthesis in
their robustness
evaluation~\cite{oreilly2025shallow,rawbench2025}.
Meanwhile, watermark designers increasingly embed the watermark in the
semantic latent space of a neural encoder to gain robustness to neural
re-synthesis. The rationale is that re-synthesis must preserve speech
intelligibility and therefore leaves semantic features largely intact.

This robustness, however, also reveals where the watermark is. If the
watermark survives reconstruction by a neural audio codec, it must be present
in the latent representation of the same codec. An attacker can therefore look for it
there, and the challenge is to separate it from the other latent features.
This motivates us to propose LatentAttack, a watermark removal framework.

\begin{algorithm}[t]
\caption{Training and inference}
\label{alg:attack}
\begin{algorithmic}[1]
\REQUIRE frozen codec $(E,Q,\mathrm{Dec})$; watermark embedder; speech corpus
$\mathcal{X}$; strength scales $\mathcal{A}$; coefficient $k$
\STATE $\mathrm{lat}(x) := \tilde Q(E(x))$ \COMMENT{(\ref{eq:latent})}
\STATE \textit{Training pairs, computed once}
\FORALL{$x \in \mathcal{X}$}
  \STATE $x_{\mathrm{wm}} \gets$ embedder output for $x$, random payload
  \STATE $x_{\mathrm{clean}} \gets$ unwatermarked reference of $x_{\mathrm{wm}}$
  \STATE $\alpha \gets$ uniform draw from $\mathcal{A}$
  \STATE $x_{\mathrm{wm}} \gets x_{\mathrm{clean}} + \alpha\,(x_{\mathrm{wm}} - x_{\mathrm{clean}})$
  \STATE store $z_{\mathrm{clean}} \gets \mathrm{lat}(x_{\mathrm{clean}})$ and $z_{\mathrm{wm}} \gets \mathrm{lat}(x_{\mathrm{wm}})$
\ENDFOR
\STATE \textit{Training of the generator $f_{\theta}$}
\STATE initialise $\theta$ with a zero output layer, so $f_{\theta}\equiv 0$
\FOR{each training step}
  \STATE draw a batch of stored pairs; cut both latents of a pair to the same
  random window of $T_{c}$ frames
  \STATE $r \gets z_{\mathrm{wm}} - z_{\mathrm{clean}}$; evaluate (\ref{eq:loss}) and average over the batch
  \STATE update $\theta$ by a gradient step
  \STATE periodically, keep $\theta$ if the mean validation $\rho$ improved
\ENDFOR
\STATE \textit{Inference: uses $x_{\mathrm{wm}}$ only}
\STATE $z_{\mathrm{wm}} \gets \mathrm{lat}(x_{\mathrm{wm}})$
\STATE $\hat r \gets f_{\theta}(z_{\mathrm{wm}})$ \COMMENT{one pass, whole utterance}
\STATE $z_{\mathrm{unwm}} \gets z_{\mathrm{wm}} - k\,\hat r$
\RETURN $x_{\mathrm{unwm}} \gets \mathrm{Dec}(z_{\mathrm{unwm}})$
\end{algorithmic}
\end{algorithm}

\subsection{Threat Model}
\label{sec:threat}

We consider a black-box attacker who can use the watermark embedder but has
no access to the detector. Given a watermarked utterance $x_{\mathrm{wm}}$,
the attacker aims to remove the watermark while preserving speech quality. The
attacker can watermark arbitrary speech with the embedder to obtain pairs of
clean and watermarked speech, and has free access to the pretrained weights of
public neural audio codecs. This setting is realistic, as most existing
watermarking schemes make their embedders publicly accessible through an API.

\subsection{Our Method}
\label{sec:method:ours}
We propose LatentAttack, a watermark removal framework that works in the
continuous latent space of a neural audio codec (Fig.~\ref{fig:overview}). It
predicts the change a watermark causes in the codec latent and subtracts a
scaled copy of this prediction before decoding. The framework has three components, as follows:

\textbf{Watermark embedder:} The embedder of the target scheme, which is used
only to construct the training data. Applied to speech selected by the
attacker, it produces pairs consisting of a clean recording
$x_{\mathrm{clean}}$ and its watermarked counterpart $x_{\mathrm{wm}}$. The
framework extends to another scheme by substituting the corresponding
embedder, and pairs from multiple schemes can be combined to train a single
generator for all of them.

\textbf{Neural audio codec:}\label{sec:method:latent} A pretrained codec that
is selected by the attacker and kept frozen. It comprises an encoder $E$, a
quantiser $Q$ and a decoder $\mathrm{Dec}$, and reconstructs an input waveform
$x$ as $\mathrm{Dec}(Q(E(x)))$.
Within $Q$, each codebook lookup replaces a continuous vector with its nearest
codeword. We omit this step while retaining all other operations of the
quantiser, which yields the continuous latent
\begin{equation}
z \;=\; \tilde Q\big(E(x)\big) \;\in\; \mathbb{R}^{d\times T},
\label{eq:latent}
\end{equation}
where $\tilde Q$ denotes $Q$ with every codebook lookup replaced by the
identity mapping, $d$ is the latent dimension and $T$ is the number of frames.
The watermark is predicted and subtracted in this latent, and the decoder
converts the modified latent back into speech. Omitting the lookup ensures
that a modification of $z$ reaches the decoder unchanged, whereas a
modification applied before a codebook lookup may be partly cancelled when the
vector is rounded to its nearest codeword. Retaining the remaining operations
of $Q$, in particular the projections into and out of the codebook space,
keeps $z$ within the subspace of quantised latents on which the decoder was
trained. Each instance of the framework is named after its codec and written as
LatentAttack~(codec). The choice of codec determines the baseline quality of
the output, since the framework returns $\mathrm{Dec}(z)$ when nothing is
subtracted.

\textbf{Watermark residual generator:} A neural network $f_{\theta}$, which is
the only trainable component of the framework. Embedding a watermark shifts
the codec latent of a clean recording $x_{\mathrm{clean}}$ from
$z_{\mathrm{clean}}$ to $z_{\mathrm{wm}}$. We define the \emph{watermark
residual} as their difference,
\begin{equation}
r \;=\; z_{\mathrm{wm}} - z_{\mathrm{clean}}.
\label{eq:residual}
\end{equation}
The generator predicts this residual from the watermarked latent alone,
$\hat r = f_{\theta}(z_{\mathrm{wm}})$.

The remainder of this section presents the architecture of the generator,
followed by its training and inference procedures, which are summarised in
Algorithm~\ref{alg:attack}.

\subsubsection{Generator Architecture}
\label{sec:method:generator}
The generator maps a latent of $d$ channels and $T$ frames to a residual of the
same shape, one residual frame per latent frame (Fig.~\ref{fig:generator}). It
comprises an input stage, a stack of Conformer
blocks~\cite{gulati2020conformer} and an output stage.

\emph{Input and output stages.} The input stage first applies group
normalisation with a single group, which standardises the latent with one mean
and one variance computed over all channels and frames and then applies a
learnable scale and shift per channel; this renders $f_{\theta}$ invariant to
a global gain or offset of $z$. A pointwise ($1\times1$) convolution then maps
the $d$ channels to the model width. The output stage is a second pointwise
convolution that maps the hidden representation back to $d$ channels. Its
weights and bias are initialised to zero, so that training starts from
$f_{\theta}\equiv 0$, at which point the framework returns
$\mathrm{Dec}(z_{\mathrm{wm}})$.

\emph{Conformer blocks.} A Conformer block combines self-attention, which
relates every frame to every other frame of the utterance, with convolution,
which models local patterns. Each block computes
\begin{equation}
\begin{aligned}
h &\leftarrow h + \tfrac{1}{2}\,\mathrm{FFN}_{1}(h), \\
h &\leftarrow h + \mathrm{MHSA}(h), \\
h &\leftarrow h + \mathrm{Conv}(h), \\
h &\leftarrow \mathrm{LN}\big(h + \tfrac{1}{2}\,\mathrm{FFN}_{2}(h)\big),
\end{aligned}
\label{eq:block}
\end{equation}
in this order, where $h$ denotes the hidden representation inside the block,
which has $T$ frames and as many channels as the model width; $\mathrm{FFN}_{1}$
and $\mathrm{FFN}_{2}$ are feed-forward modules, $\mathrm{MHSA}$ is multi-head
self-attention and $\mathrm{Conv}$ is a convolution module, each of which
begins with layer normalisation (LN).

Compared with the reference Conformer~\cite{gulati2020conformer}, which was
designed for speech recognition, we make three modifications to adapt it to
LatentAttack. First, it has no subsampling front end, because its output
must be aligned with the latent frame by frame. Second, its convolution module
uses single-group normalisation instead of batch normalisation. Third, rotary
position embeddings (RoPE)~\cite{su2024roformer} replace the relative
sinusoidal position encoding of the reference. The generator depends on the
codec only through $d$,
and the same architecture is therefore used for every codec. The
hyperparameters are given in Section~\ref{sec:exp:setup}.

\begin{table*}[!t]
\caption{Detection criterion of each scheme. A watermarked utterance that meets it counts as a true positive; the bit thresholds give a 1\,\% FPR on unwatermarked LibriTTS crops, and WavMark keeps the rule of its official detector.}
\label{tab:protocol}
\centering
\small
\begin{tabular}{@{}llcl@{}}
\toprule
Scheme & Robustness & Payload (bits) & Detection criterion \\
\midrule
AlignMark & neural re-synth. & 16 & $\geq 14$ of 16 bits match \\
VoiceMark & neural re-synth. & 16 & $\geq 14$ of 16 bits match \\
NeuMark & neural re-synth. & 16 & $\geq 14$ of 16 bits match \\
AudioSeal & signal-level & 16 & $\geq 13$ of 16 bits match \\
WavMark & signal-level & 16 & all 16 sync bits match \\
Timbre & signal-level & 10 & all 10 bits match \\
Perth & signal-level & 0 & detector confidence $>0.5$ \\
\bottomrule
\end{tabular}
\end{table*}

\subsubsection{Training}
\label{sec:method:loss}
\emph{Training pairs.} For each recording in the attacker's speech corpus, the
embedder produces a watermarked version $x_{\mathrm{wm}}$ with a random
payload. To expose the generator to different watermark strengths, each pair is
rescaled in the waveform domain,
$x_{\mathrm{wm}} \leftarrow x_{\mathrm{clean}} + \alpha\,(x_{\mathrm{wm}} -
x_{\mathrm{clean}})$, with $\alpha$ drawn uniformly from a small set
$\mathcal{A}$ of scales around one. Both signals are mapped to latents once by
(\ref{eq:latent}) and stored; no gradient passes through the codec or the
embedder.

\emph{Objective.} Each training step draws a batch of pairs and cuts the same
random window of $T_{c}$ frames from both latents of a pair. With
$\hat r = f_{\theta}(z_{\mathrm{wm}})$ on the window, the loss of one window is
\begin{equation}
\begin{alignedat}{2}
&\mathcal{L} &&= \lambda_{\mathrm{fit}}\,\mathcal{L}_{\mathrm{fit}}
 + \lambda_{\mathrm{id}}\,\mathcal{L}_{\mathrm{id}}
 + \lambda_{\mathrm{mag}}\,\mathcal{L}_{\mathrm{mag}},\\
&\mathcal{L}_{\mathrm{fit}} &&= \|r-\hat r\|^{2}\,/\,\|r\|^{2},\\
&\mathcal{L}_{\mathrm{id}} &&= \|f_{\theta}(z_{\mathrm{clean}})\|^{2}\,/\,\|r\|^{2},\\
&\mathcal{L}_{\mathrm{mag}} &&= \|\hat r\|^{2}\,/\,\|r\|^{2},
\end{alignedat}
\label{eq:loss}
\end{equation}
where $\lambda_{\mathrm{fit}}$, $\lambda_{\mathrm{id}}$ and
$\lambda_{\mathrm{mag}}$ are loss weights and the
norms are Frobenius norms over all channels and frames of the window. The common
denominator $\|r\|^{2}$ is the energy of the true residual in the window; in
practice it is bounded below by $\varepsilon=10^{-6}$ so that the losses stay
finite when $r$ is close to zero. Dividing by it measures each loss relative to
the strength of the watermark, so that windows with weak and with strong
watermarks contribute comparably.
Under this normalisation, the fitting loss $\mathcal{L}_{\mathrm{fit}}$
measures relative prediction error. The identity loss $\mathcal{L}_{\mathrm{id}}$
passes unwatermarked latents through the same network and drives its output
towards zero, so that the attack alters unwatermarked speech as little as
possible,
while the magnitude loss $\mathcal{L}_{\mathrm{mag}}$ weakly penalises
prediction energy.

\emph{Checkpoint selection.} We measure how much of the true residual a
prediction recovers by the \emph{projection coefficient}
\begin{equation}
\rho \;=\; \frac{\langle \hat r, r\rangle}{\|r\|^{2}},
\label{eq:rho}
\end{equation}
which is $1$ for a perfect prediction. We keep the checkpoint with the highest
$\rho$ on held-out pairs.

\subsubsection{Inference}
\label{sec:method:k}
The attack takes the watermarked speech $x_{\mathrm{wm}}$ as its only input and
computes
\begin{equation}
\begin{aligned}
z_{\mathrm{wm}} &= \tilde Q\big(E(x_{\mathrm{wm}})\big), &
\hat r &= f_{\theta}(z_{\mathrm{wm}}), \\
z_{\mathrm{unwm}} &= z_{\mathrm{wm}} - k\,\hat r, &
x_{\mathrm{unwm}} &= \mathrm{Dec}(z_{\mathrm{unwm}}),
\end{aligned}
\label{eq:attack}
\end{equation}
where the generator processes the whole utterance in a single pass. The scalar
$k$ is the \emph{over-subtraction coefficient}, the only free parameter at
inference: a larger $k$ removes more of the watermark at the cost of speech
quality.
\section{Experiments}
\label{sec:exp}

\subsection{Setup}
\label{sec:exp:setup}
\subsubsection{Data}
\textbf{Training data:} We train on LibriTTS~\cite{zen2019libritts}
train-clean-100, from which we draw $16{,}763$ utterances of 3--10\,s
from 243 speakers, about 27\,h in total. We embed watermarks into them with
AlignMark, VoiceMark and NeuMark to obtain pairs of clean and watermarked
speech.

\textbf{Test data:} We test on 200 utterances from each of five corpora:
LibriTTS test-clean (36 speakers, none of them in the training data),
VCTK~\cite{veaux2017vctk} (100 speakers), Expresso~\cite{nguyen2023expresso}
(50 from each of its four speakers), the Mandarin
AISHELL-3~\cite{shi2021aishell3} (143 speakers) and the Japanese part of Common
Voice~17.0~\cite{ardila2020commonvoice} (200 speakers). All utterances are at least
3\,s long.

\textbf{Calibration data:} The detection threshold for each corpus is
calibrated on unwatermarked 6.4\,s crops, one from each utterance of that
corpus that lies outside its test set and lasts at least 6.4\,s, up to
$2{,}000$ crops.

\subsubsection{Watermarks and Codecs}
\textbf{Watermarks:} We evaluate seven schemes (Table~\ref{tab:protocol}):
AudioSeal~\cite{sanroman2024audioseal}, WavMark~\cite{chen2023wavmark},
Timbre~\cite{liu2024timbre}, Perth~\cite{perth},
AlignMark~\cite{li2026alignmark}, VoiceMark~\cite{li2025voicemark} and
NeuMark~\cite{wu2026neumark}, each with its released embedder and detector.

\textbf{Codecs:} We run the LatentAttack framework in the latent spaces of
four pretrained codecs:
Mimi, the audio tokenizer of Moshi~\cite{defossez2024moshi}; Qwen-12Hz, the
tokenizer of
Qwen3-TTS~\cite{hu2026qwen3tts}; Fish~S2, the audio tokenizer of Fish Audio
S2~\cite{liao2026fishs2}; and MOSS, the MOSS-Audio-Tokenizer~\cite{gong2026moss}.

\textbf{Preprocessing:} All audio is resampled to 24\,kHz. A codec that
operates at another sampling rate receives the audio at that rate, and its
output is resampled back to 24\,kHz.

\subsubsection{Implementation}
\textbf{Training:} We train one watermark residual generator per codec, LatentAttack~(Mimi),
LatentAttack~(Qwen-12Hz), LatentAttack~(Fish~S2) and LatentAttack~(MOSS), each
on the pairs of the three schemes in equal parts, and apply each unchanged to
all seven schemes. Every generator has four Conformer blocks of width $256$
with four attention heads, a feed-forward width of $1024$ and a depthwise
convolution kernel of $15$, without dropout. The strength scales are
$\mathcal{A}=\{0.5, 0.7, 1.0, 1.4\}$ and the loss weights are
$\lambda_{\mathrm{fit}}=\lambda_{\mathrm{id}}=1$ and $\lambda_{\mathrm{mag}}=0.01$. Each generator is
trained for 30{,}000 steps with AdamW at a learning rate of $3\times10^{-4}$.

\textbf{Inference:} Throughout the experiments we use $k=1.5$ for every scheme;
Section~\ref{sec:exp:k} analyses the sensitivity to $k$.

\begin{table*}[!t]
\caption{Watermark removal per scheme, TPR/BER ($N=200$, $k=1.5$). Bold: TPR of at most $0.1$ or BER of at least $0.45$.}
\label{tab:removal}
\centering
\footnotesize
\setlength{\tabcolsep}{5pt}
\begin{tabular}{@{}llccccccc@{}}
\toprule
Category & Attack & AlignMark & VoiceMark & NeuMark & AudioSeal & WavMark & Timbre & Perth \\
\midrule
\multirow{11}{*}{\shortstack[l]{Signal-level\\attacks}} & Gaussian noise, 20 dB & 1.00/0.00 & 0.30/0.27 & 0.56/0.15 & 1.00/0.01 & 0.32/0.36 & 0.95/0.01 & 0.94 \\
 & Pink noise, 20 dB & 1.00/0.00 & 0.73/0.09 & 0.69/0.10 & 1.00/0.01 & 0.81/0.11 & 0.99/0.00 & 0.81 \\
 & Low-pass, 3 kHz & 0.29/0.35 & \textbf{0.06}/0.35 & \textbf{0.06}/0.41 & 1.00/0.00 & 0.91/0.05 & 0.99/0.00 & 1.00 \\
 & High-pass, 300 Hz & 0.96/0.02 & 0.99/0.01 & 0.99/0.00 & 1.00/0.00 & 1.00/0.00 & 1.00/0.00 & 0.96 \\
 & Band-pass, 0.3--3.4 kHz & 0.71/0.16 & \textbf{0.06}/0.33 & \textbf{0.05}/0.41 & 1.00/0.00 & 1.00/0.00 & 1.00/0.00 & 0.96 \\
 & MP3, 32 kbps & 0.98/0.01 & 0.98/0.01 & 0.98/0.00 & 1.00/0.00 & 1.00/0.00 & 1.00/0.00 & 1.00 \\
 & Opus, 32 kbps & 0.99/0.00 & 0.95/0.02 & 0.98/0.00 & 1.00/0.00 & 1.00/0.00 & 1.00/0.00 & 1.00 \\
 & Resample to 16 kHz & 1.00/0.00 & 0.98/0.01 & 0.99/0.00 & 1.00/0.00 & 1.00/0.00 & 1.00/0.00 & 1.00 \\
 & Time-stretch, $1.1\times$ & 0.97/0.03 & 0.91/0.03 & 0.77/0.07 & 1.00/0.01 & 1.00/0.00 & 1.00/0.00 & 1.00 \\
 & Echo & 0.99/0.01 & 0.95/0.02 & 0.98/0.01 & 1.00/0.00 & 1.00/0.00 & 1.00/0.00 & 1.00 \\
 & Crop, 10\% & 0.99/0.00 & 0.97/0.01 & 0.98/0.00 & 0.28/0.35 & 1.00/0.00 & 1.00/0.00 & 1.00 \\
\midrule
\multirow{11}{*}{\shortstack[l]{Neural\\re-synthesis}} & HiFi-GAN & 0.98/0.01 & 0.97/0.02 & 0.97/0.01 & \textbf{0.01}/\textbf{0.51} & \textbf{0.00}/\textbf{0.50} & 0.80/0.02 & \textbf{0.03} \\
 & BigVGAN & 0.98/0.01 & 0.97/0.01 & 0.99/0.00 & 0.64/0.19 & \textbf{0.00}/\textbf{0.50} & 1.00/0.00 & 1.00 \\
 & Vocos & 0.99/0.01 & 0.86/0.05 & 0.88/0.05 & \textbf{0.01}/\textbf{0.51} & \textbf{0.00}/\textbf{0.50} & 1.00/0.00 & 0.92 \\
 & EnCodec & 1.00/0.00 & 0.95/0.02 & 0.96/0.01 & 0.99/0.02 & \textbf{0.00}/\textbf{0.50} & \textbf{0.04}/0.30 & 0.51 \\
 & DAC & 0.99/0.01 & 0.89/0.05 & 0.91/0.03 & 1.00/0.00 & \textbf{0.00}/\textbf{0.50} & 0.12/0.19 & 0.90 \\
 & SpeechTokenizer & 0.95/0.03 & 0.86/0.05 & 0.84/0.06 & \textbf{0.00}/\textbf{0.50} & \textbf{0.00}/\textbf{0.50} & \textbf{0.01}/0.44 & \textbf{0.02} \\
 & FACodec & 0.96/0.04 & 0.61/0.13 & 0.53/0.16 & \textbf{0.01}/\textbf{0.50} & \textbf{0.00}/\textbf{0.50} & \textbf{0.00}/\textbf{0.47} & \textbf{0.04} \\
 & Mimi & 0.99/0.01 & 0.92/0.03 & 0.93/0.02 & \textbf{0.01}/\textbf{0.50} & \textbf{0.00}/\textbf{0.50} & \textbf{0.00}/0.43 & \textbf{0.01} \\
 & Qwen-12Hz & 0.97/0.02 & 0.94/0.03 & 0.94/0.01 & \textbf{0.00}/\textbf{0.51} & \textbf{0.00}/\textbf{0.50} & \textbf{0.03}/0.38 & \textbf{0.01} \\
 & Fish S2 & 0.97/0.02 & 0.91/0.03 & 0.90/0.03 & \textbf{0.01}/\textbf{0.49} & \textbf{0.00}/\textbf{0.50} & \textbf{0.01}/0.40 & \textbf{0.00} \\
 & MOSS & 0.98/0.01 & 0.97/0.02 & 0.97/0.01 & \textbf{0.02}/\textbf{0.49} & \textbf{0.00}/\textbf{0.50} & \textbf{0.04}/0.28 & 0.13 \\
\midrule
\multirow{9}{*}{\shortstack[l]{Intentional\\removal attacks}} & DiffErase-mel & 0.27/0.23 & 0.84/0.06 & 0.61/0.14 & \textbf{0.02}/\textbf{0.51} & \textbf{0.00}/\textbf{0.50} & 0.14/0.21 & \textbf{0.04} \\
 & DiffErase-latent & 0.17/0.26 & 0.55/0.16 & 0.20/0.30 & \textbf{0.01}/\textbf{0.50} & \textbf{0.00}/\textbf{0.50} & \textbf{0.07}/0.23 & \textbf{0.01} \\
 & Noise $+$ SGMSE$+$ & 0.97/0.01 & 0.86/0.04 & 0.66/0.12 & 0.57/0.20 & \textbf{0.00}/\textbf{0.50} & 0.72/0.04 & 0.46 \\
 & Noise $+$ UniSE & 0.17/0.27 & 0.15/0.34 & \textbf{0.06}/0.40 & \textbf{0.00}/\textbf{0.50} & \textbf{0.00}/\textbf{0.50} & \textbf{0.00}/\textbf{0.49} & \textbf{0.02} \\
 & DCCRN &  &  &  & \textcolor[gray]{0.55}{0.25/0.32} & \textcolor[gray]{0.55}{0.23/0.39} &  &  \\
 & LatentAttack (Mimi) & \textbf{0.04}/\textbf{0.50} & \textbf{0.00}/\textbf{0.52} & \textbf{0.00}/\textbf{0.50} & \textbf{0.00}/\textbf{0.50} & \textbf{0.00}/\textbf{0.50} & \textbf{0.01}/0.40 & \textbf{0.03} \\
 & LatentAttack (Qwen-12Hz) & 0.28/0.40 & \textbf{0.00}/\textbf{0.51} & \textbf{0.00}/\textbf{0.52} & \textbf{0.01}/\textbf{0.51} & \textbf{0.00}/\textbf{0.50} & \textbf{0.04}/0.33 & \textbf{0.05} \\
 & LatentAttack (Fish S2) & \textbf{0.04}/\textbf{0.57} & \textbf{0.00}/\textbf{0.50} & \textbf{0.00}/\textbf{0.50} & \textbf{0.01}/\textbf{0.51} & \textbf{0.00}/\textbf{0.50} & \textbf{0.01}/0.38 & \textbf{0.00} \\
 & LatentAttack (MOSS) & 0.15/0.44 & \textbf{0.00}/\textbf{0.53} & \textbf{0.00}/\textbf{0.50} & \textbf{0.02}/\textbf{0.49} & \textbf{0.00}/\textbf{0.50} & \textbf{0.03}/0.32 & 0.16 \\
\bottomrule
\end{tabular}
\end{table*}

\subsection{Evaluation Metrics}
\label{sec:exp:protocol}
\subsubsection{Watermark Survival}
\textbf{True-positive rate (TPR):} the fraction of attacked watermarked
utterances whose detection score is above the threshold $\tau$. In the
following sections we call it the detection rate and regard a watermark as
removed when its TPR is $0.1$ or below. For AlignMark, VoiceMark, NeuMark,
AudioSeal and Timbre, the score is the number of bits that match the known
payload, and $\tau$ is the 99th percentile of the score on the calibration
crops of the test corpus, which gives a
false-positive rate (FPR) of at most 1\% on clean speech. WavMark and Perth keep their
official rules. The WavMark detector slides a 1\,s window along the utterance in
50\,ms steps and detects the watermark when all 16 sync bits of at least one
window match. Perth requires
a confidence above $0.5$.
Table~\ref{tab:protocol} lists the resulting detection criterion of each scheme. All thresholds are fixed before any attack
and shared by all attacks.

\textbf{Bit error rate (BER):} the fraction of bits in the payload extracted
from the attacked utterance that differ from the embedded payload. It is $0.5$
at chance. For WavMark, the extracted payload is the bitwise majority over the
windows whose sync bits all match, and an utterance with no such window counts
as a BER of $0.5$. It mainly measures attribution, that is, whether the extracted
payload still identifies the source of the audio. We regard a payload with a
BER of $0.45$ or above as no longer attributable. In particular, Perth is a zero-bit watermark, so no BER can be
computed for it.

\subsubsection{Quality Evaluation}
We evaluate speech quality, with full-reference and no-reference metrics, and
content preservation.

\textbf{Full-reference speech quality:} We use perceptual evaluation of speech quality
(PESQ)~\cite{rix2001pesq}, the Virtual Speech Quality Objective Listener
(ViSQOL)~\cite{chinen2020visqol}, the scale-invariant signal-to-noise ratio
(SI-SNR) and extended short-time objective intelligibility
(ESTOI)~\cite{jensen2016estoi}.
These metrics compare the attacked signal with a reference. The
reference is the original recording after watermark embedding.

\textbf{No-reference speech quality:} UTMOS~\cite{saeki2022utmos} predicts a mean opinion
score (MOS) from the attacked signal alone. SQMOS, the subjective-score
predictor of TorchAudio-Squim~\cite{kumar2023squim}, predicts a MOS given a
different clean utterance as a reference. Neither needs the attacked signal to be
aligned with a reference.

\textbf{Content preservation:} The word error rate (WER) is measured between
the Whisper~\cite{radford2023whisper} transcription of the attacked signal and
the LibriTTS transcript. The speaker similarity (Spk) is the cosine between the
WavLM~\cite{chen2022wavlm} speaker-verification embeddings of the attacked
signal and of the original recording.

\begin{table*}[!t]
\caption{Watermark removal and speech quality averaged over the seven schemes ($N=200$, $k=1.5$). Bold: TPR of at most $0.1$, BER of at least $0.45$, and the best of each other column within a category.}
\label{tab:compare}
\centering
\footnotesize
\setlength{\tabcolsep}{4pt}
\begin{tabular}{@{}llcccccccccc@{}}
\toprule
& & \multicolumn{2}{c}{Detection} & \multicolumn{6}{c}{Speech quality} & \multicolumn{2}{c}{Content preservation} \\
\cmidrule(lr){3-4}\cmidrule(lr){5-10}\cmidrule(lr){11-12}
Category & Attack & TPR & BER & PESQ & ESTOI & ViSQOL & SI-SNR & UTMOS & SQMOS & WER & Spk \\
\midrule
\multirow{11}{*}{\shortstack[l]{Signal-level\\attacks}} & Gaussian noise, 20 dB & 0.72 & 0.134 & 1.85 & 0.925 & 1.86 & 20.0 & 3.24 & 3.81 & 2.49 & 0.966 \\
 & Pink noise, 20 dB & 0.86 & 0.054 & 2.31 & 0.937 & 2.75 & 20.2 & 3.54 & 3.81 & 2.43 & 0.971 \\
 & Low-pass, 3 kHz & 0.61 & 0.193 & 3.44 & 0.979 & 3.34 & 15.1 & 3.50 & 2.99 & 2.71 & 0.960 \\
 & High-pass, 300 Hz & 0.99 & 0.004 & 3.35 & 0.778 & 3.22 & 5.3 & 3.19 & 3.57 & 2.46 & 0.973 \\
 & Band-pass, 0.3--3.4 kHz & 0.68 & 0.150 & 2.79 & 0.757 & 2.84 & 3.7 & 2.63 & 2.82 & 2.78 & 0.954 \\
 & MP3, 32 kbps & 0.99 & 0.005 & 3.91 & 0.982 & 4.23 & 17.2 & 3.80 & 4.20 & 2.46 & 0.985 \\
 & Opus, 32 kbps & 0.99 & 0.004 & 4.46 & 0.986 & 4.22 & 16.8 & 3.87 & 4.20 & \textbf{2.31} & 0.986 \\
 & Resample to 16 kHz & 1.00 & 0.002 & \textbf{4.64} & \textbf{1.000} & \textbf{4.48} & 40.3 & \textbf{3.95} & \textbf{4.27} & 2.35 & \textbf{0.988} \\
 & Time-stretch, $1.1\times$ & 0.95 & 0.024 & 1.57 & 0.002 & 2.09 & -19.2 & 1.31 & 4.01 & 4.68 & 0.942 \\
 & Echo & 0.99 & 0.006 & 1.46 & 0.809 & 2.14 & 8.0 & 1.88 & 3.89 & 3.57 & 0.966 \\
 & Crop, 10\% & 0.89 & 0.061 & \textbf{4.64} & \textbf{1.000} & 4.43 & \textbf{145.6} & 3.94 & 4.26 & 15.63 & 0.985 \\
\midrule
\multirow{11}{*}{\shortstack[l]{Neural\\re-synthesis}} & HiFi-GAN & 0.54 & 0.178 & 3.11 & 0.935 & 4.34 & -25.5 & 3.47 & 4.19 & 2.33 & 0.978 \\
 & BigVGAN & 0.80 & 0.119 & \textbf{4.30} & \textbf{0.988} & \textbf{4.46} & -7.1 & 3.89 & 4.26 & 2.39 & 0.985 \\
 & Vocos & 0.66 & 0.184 & 2.39 & 0.883 & 3.87 & -27.4 & 2.04 & 3.74 & 2.69 & 0.963 \\
 & EnCodec & 0.64 & 0.142 & 3.75 & 0.955 & 3.97 & 8.4 & 3.63 & 4.14 & 2.48 & 0.980 \\
 & DAC & 0.69 & 0.130 & 3.92 & 0.944 & 3.98 & \textbf{10.6} & 3.79 & 4.23 & 2.60 & 0.981 \\
 & SpeechTokenizer & 0.38 & 0.263 & 2.84 & 0.876 & 3.32 & 2.4 & 3.83 & 4.27 & 2.96 & 0.974 \\
 & FACodec & 0.31 & 0.299 & 2.93 & 0.899 & 3.26 & 4.1 & \textbf{4.08} & \textbf{4.32} & 2.92 & 0.974 \\
 & Mimi & 0.41 & 0.249 & 3.46 & 0.926 & 3.70 & 8.0 & 3.85 & 4.23 & 2.63 & 0.981 \\
 & Qwen-12Hz & 0.41 & 0.242 & 3.22 & 0.921 & 3.98 & 3.9 & \textbf{4.08} & 4.30 & 2.62 & 0.982 \\
 & Fish S2 & 0.40 & 0.247 & 3.30 & 0.922 & 3.91 & 6.6 & 4.07 & 4.30 & 2.69 & 0.980 \\
 & MOSS & 0.45 & 0.217 & 3.72 & 0.947 & 4.09 & 9.4 & 4.04 & 4.30 & \textbf{2.31} & \textbf{0.986} \\
\midrule
\multirow{9}{*}{\shortstack[l]{Intentional\\removal attacks}} & DiffErase-mel & 0.27 & 0.275 & 1.60 & 0.728 & 2.06 & -28.2 & 3.47 & 4.31 & 12.95 & 0.943 \\
 & DiffErase-latent & 0.14 & 0.324 & 1.58 & 0.708 & 1.65 & -29.1 & 2.99 & 4.07 & 15.94 & 0.920 \\
 & Noise $+$ SGMSE$+$ & 0.61 & 0.152 & 2.92 & \textbf{0.954} & 2.90 & \textbf{22.4} & 3.95 & 4.24 & 4.36 & 0.977 \\
 & Noise $+$ UniSE & \textbf{0.06} & 0.417 & 2.08 & 0.830 & 2.13 & -18.2 & 4.12 & 4.30 & 3.96 & 0.962 \\
 & DCCRN & \textcolor[gray]{0.55}{0.24} & \textcolor[gray]{0.55}{0.354} & \textcolor[gray]{0.55}{4.52} & \textcolor[gray]{0.55}{0.998} & \textcolor[gray]{0.55}{4.25} & \textcolor[gray]{0.55}{32.0} & \textcolor[gray]{0.55}{4.11} & \textcolor[gray]{0.55}{4.30} & \textcolor[gray]{0.55}{2.11} & \textcolor[gray]{0.55}{0.999} \\
 & LatentAttack (Mimi) & \textbf{0.01} & \textbf{0.485} & \textbf{3.52} & 0.929 & 3.14 & 8.4 & 3.93 & 4.24 & 2.62 & 0.987 \\
 & LatentAttack (Qwen-12Hz) & \textbf{0.05} & \textbf{0.462} & 3.38 & 0.933 & \textbf{3.48} & 5.4 & \textbf{4.23} & \textbf{4.32} & \textbf{2.43} & \textbf{0.989} \\
 & LatentAttack (Fish S2) & \textbf{0.01} & \textbf{0.492} & 3.23 & 0.922 & 3.36 & 6.6 & 4.16 & \textbf{4.32} & 2.58 & 0.986 \\
 & LatentAttack (MOSS) & \textbf{0.05} & \textbf{0.462} & 3.50 & 0.937 & 3.42 & 8.4 & 4.13 & 4.31 & 2.48 & \textbf{0.989} \\
\bottomrule
\end{tabular}
\end{table*}

\begin{table*}[!t]
\caption{LatentAttack in the latent space of each neural audio codec on unseen corpora, TPR/BER ($N=200$, $k=1.5$). Bold: TPR of at most $0.1$ or BER of at least $0.45$.}
\label{tab:general}
\centering
\footnotesize
\setlength{\tabcolsep}{5pt}
\setlength{\aboverulesep}{0pt}
\setlength{\belowrulesep}{0pt}
\renewcommand{\arraystretch}{1.15}
\begin{tabular}{@{}lcccc|cccc@{}}
\toprule
 & \multicolumn{4}{c|}{VCTK-200} & \multicolumn{4}{c}{Expresso-200} \\
\cmidrule(lr){2-5}\cmidrule(lr){6-9}
Scheme & Mimi & Qwen-12Hz & Fish~S2 & MOSS & Mimi & Qwen-12Hz & Fish~S2 & MOSS \\
\midrule
AlignMark & \textbf{0.07}/\textbf{0.50} & 0.11/\textbf{0.50} & \textbf{0.01}/\textbf{0.61} & 0.23/0.38 & 0.10/\textbf{0.47} & 0.20/0.42 & \textbf{0.03}/\textbf{0.55} & 0.15/0.41 \\
VoiceMark & \textbf{0.00}/\textbf{0.52} & \textbf{0.00}/\textbf{0.52} & \textbf{0.00}/\textbf{0.50} & \textbf{0.00}/\textbf{0.52} & \textbf{0.00}/\textbf{0.52} & \textbf{0.00}/\textbf{0.52} & \textbf{0.00}/\textbf{0.52} & \textbf{0.00}/\textbf{0.52} \\
NeuMark & \textbf{0.01}/\textbf{0.49} & \textbf{0.00}/\textbf{0.50} & \textbf{0.01}/\textbf{0.48} & \textbf{0.03}/\textbf{0.49} & \textbf{0.03}/\textbf{0.49} & \textbf{0.00}/\textbf{0.51} & \textbf{0.01}/\textbf{0.51} & \textbf{0.01}/\textbf{0.50} \\
AudioSeal & \textbf{0.00}/\textbf{0.51} & \textbf{0.01}/\textbf{0.49} & \textbf{0.02}/\textbf{0.49} & \textbf{0.02}/\textbf{0.49} & \textbf{0.02}/\textbf{0.49} & \textbf{0.01}/\textbf{0.50} & \textbf{0.01}/\textbf{0.50} & \textbf{0.01}/\textbf{0.49} \\
WavMark & \textbf{0.00}/\textbf{0.50} & \textbf{0.00}/\textbf{0.50} & \textbf{0.00}/\textbf{0.50} & \textbf{0.00}/\textbf{0.50} & \textbf{0.00}/\textbf{0.50} & \textbf{0.00}/\textbf{0.50} & \textbf{0.00}/\textbf{0.50} & \textbf{0.00}/\textbf{0.50} \\
Timbre & \textbf{0.01}/0.41 & \textbf{0.01}/0.32 & \textbf{0.01}/0.35 & \textbf{0.06}/0.28 & \textbf{0.06}/0.41 & 0.12/0.31 & \textbf{0.05}/0.38 & 0.20/0.29 \\
Perth & \textbf{0.01} & \textbf{0.01} & \textbf{0.00} & \textbf{0.01} & \textbf{0.00} & \textbf{0.00} & \textbf{0.00} & \textbf{0.01} \\
\midrule
 & \multicolumn{4}{c|}{AISHELL-3-200} & \multicolumn{4}{c}{Common Voice ja-200} \\
\cmidrule(lr){2-5}\cmidrule(lr){6-9}
Scheme & Mimi & Qwen-12Hz & Fish~S2 & MOSS & Mimi & Qwen-12Hz & Fish~S2 & MOSS \\
\midrule
AlignMark & \textbf{0.10}/\textbf{0.46} & 0.11/\textbf{0.49} & 0.12/\textbf{0.49} & 0.22/0.42 & \textbf{0.05}/\textbf{0.48} & \textbf{0.04}/\textbf{0.54} & \textbf{0.04}/\textbf{0.56} & 0.19/0.38 \\
VoiceMark & \textbf{0.01}/\textbf{0.52} & \textbf{0.00}/\textbf{0.52} & \textbf{0.00}/\textbf{0.51} & \textbf{0.01}/\textbf{0.51} & \textbf{0.01}/\textbf{0.51} & \textbf{0.01}/\textbf{0.52} & \textbf{0.00}/\textbf{0.52} & \textbf{0.00}/\textbf{0.52} \\
NeuMark & \textbf{0.07}/\textbf{0.46} & \textbf{0.01}/\textbf{0.52} & \textbf{0.01}/\textbf{0.51} & \textbf{0.01}/\textbf{0.51} & 0.10/0.45 & \textbf{0.07}/\textbf{0.48} & \textbf{0.01}/\textbf{0.51} & \textbf{0.03}/\textbf{0.51} \\
AudioSeal & \textbf{0.00}/\textbf{0.49} & \textbf{0.00}/\textbf{0.50} & \textbf{0.00}/\textbf{0.49} & \textbf{0.01}/\textbf{0.48} & \textbf{0.01}/\textbf{0.50} & \textbf{0.00}/\textbf{0.50} & \textbf{0.01}/\textbf{0.50} & \textbf{0.03}/\textbf{0.49} \\
WavMark & \textbf{0.00}/\textbf{0.50} & \textbf{0.00}/\textbf{0.50} & \textbf{0.00}/\textbf{0.50} & \textbf{0.00}/\textbf{0.50} & \textbf{0.00}/\textbf{0.50} & \textbf{0.00}/\textbf{0.50} & \textbf{0.00}/\textbf{0.50} & \textbf{0.00}/\textbf{0.50} \\
Timbre & \textbf{0.02}/0.42 & 0.12/0.33 & \textbf{0.06}/0.40 & 0.14/0.31 & \textbf{0.07}/0.39 & 0.14/0.33 & 0.12/0.36 & 0.17/0.29 \\
Perth & \textbf{0.01} & 0.10 & \textbf{0.00} & 0.39 & \textbf{0.05} & 0.12 & \textbf{0.01} & 0.23 \\
\bottomrule
\end{tabular}
\end{table*}

\subsection{Baselines}
\label{sec:exp:baselines}
We compare with three groups of attacks.

\textbf{Signal-level attacks:} additive Gaussian and pink noise, low-pass,
high-pass and band-pass filtering, MP3 and Opus coding at 32\,kbps, resampling
to 16\,kHz, time-stretching, echo and cropping.

\textbf{Neural re-synthesis:} the watermarked signal is passed through a
generative model, and the output of the model is kept. We use the vocoders
HiFi-GAN~\cite{kong2020hifigan}, BigVGAN~\cite{lee2023bigvgan} and
Vocos~\cite{siuzdak2024vocos}, and the neural codecs
EnCodec~\cite{defossez2023encodec}, DAC~\cite{kumar2023dac},
SpeechTokenizer~\cite{zhang2024speechtokenizer},
FACodec~\cite{ju2024facodec}, Mimi, Qwen-12Hz, Fish~S2 and MOSS.

\textbf{Intentional removal attacks:} DiffErase~\cite{differase2026} adds noise to a representation of the signal up
to a diffusion timestep $t^{\ast}$ and denoises it again, in the mel domain
(DiffErase-mel) or in a latent diffusion space (DiffErase-latent). We use the
authors' checkpoints and their reported $t^{\ast}=0.1$. Following Zhong et
al.~\cite{zhong2026enhancement}, we also test two attacks that add white noise
at a signal-to-noise ratio of 20\,dB and then apply a speech enhancer:
SGMSE$+$~\cite{richter2023sgmse}, a score-based diffusion model in the complex
STFT domain, or UniSE~\cite{yan2025unise}, a decoder-only language model.
We also apply the released DCCRN speech enhancement models of Gomez
et al.~\cite{gomez2026se}, trained against AudioSeal and WavMark, to the
scheme each was trained against. No model is available for the other five
schemes, so their DCCRN cells in Table~\ref{tab:removal} are left blank. In
Table~\ref{tab:compare}, the DCCRN row is averaged over AudioSeal and WavMark
only. It is therefore shown in grey in both tables and excluded from the
comparison.

\section{Results}
\label{sec:results}\label{sec:exp:main}
Table~\ref{tab:removal} reports the TPR and BER of every attack against each of
the seven schemes on LibriTTS test-clean. Table~\ref{tab:compare} reports their
averages over the seven schemes, together with speech quality and content
preservation. In both tables, LatentAttack uses $k=1.5$.

\subsection{Signal-Level Attacks}
\label{sec:exp:signal}
The watermarks are robust to most signal-level attacks, but additive noise and
filtering can remove some of them. Gaussian noise at 20\,dB lowers the TPR of
WavMark, VoiceMark and NeuMark to $0.32$, $0.30$ and $0.56$. After the 3\,kHz
low-pass filter, the TPR of AlignMark, VoiceMark and NeuMark falls to $0.29$,
$0.06$ and $0.06$, and after the 0.3--3.4\,kHz band-pass filter to $0.71$,
$0.06$ and $0.05$. This suggests that these watermarks, which are robust to
neural re-synthesis, tend to embed the watermark at high frequencies.

\subsection{Neural Re-Synthesis}
\label{sec:exp:resynth}
Neural re-synthesis separates the seven schemes into two groups. AudioSeal,
WavMark, Timbre and Perth are removed by most codecs: SpeechTokenizer, FACodec,
Mimi, Qwen-12Hz and Fish~S2 each reduce the TPR of all four to $0.04$ or below,
while the remaining attacks remove only some of them. By contrast, AlignMark,
VoiceMark and NeuMark remain detectable after every attack: their TPR stays at
$0.84$ or above, except after FACodec, where VoiceMark and NeuMark fall to
$0.61$ and $0.53$. These attacks also preserve speech quality, with an SQMOS of
$4.14$ or above for all except Vocos ($3.74$).

\subsection{Intentional Removal Attacks}
\label{sec:exp:intentional}
None of the existing attacks removes all seven schemes. DiffErase-mel and
DiffErase-latent remove AudioSeal, WavMark and Perth (TPR $0.04$ or below), but AlignMark, VoiceMark and
NeuMark remain detectable (TPR $0.17$--$0.84$). Both also degrade the speech
most, with a PESQ of $1.60$ and $1.58$ and a WER of $12.95$ and $15.94$\,\%.
Of the two cascades that add white noise at 20\,dB and then enhance the speech,
Noise~$+$~SGMSE$+$ removes only WavMark, whereas Noise~$+$~UniSE removes every
scheme except AlignMark and VoiceMark (TPR $0.17$ and $0.15$). The released
DCCRN models partially remove AudioSeal and WavMark, lowering their TPR to
$0.25$ and $0.23$, with the best speech quality in this group.

By contrast, LatentAttack~(Mimi) and LatentAttack~(Fish~S2) remove all seven
schemes (TPR $0.04$ or below). LatentAttack~(Qwen-12Hz) removes every scheme
except AlignMark (TPR $0.28$), and LatentAttack~(MOSS) every scheme except
AlignMark ($0.15$) and Perth ($0.16$, against $0.13$ after the MOSS round-trip
alone). Averaged over the seven schemes, the TPR is $0.05$ or below and the BER
$0.46$--$0.49$ with every codec.

LatentAttack also keeps speech quality and content preservation competitive.
Among the intentional removal attacks evaluated on all seven schemes, it has
the highest PESQ ($3.23$--$3.52$) and ViSQOL ($3.14$--$3.48$), while
Noise~$+$~SGMSE$+$ has the highest ESTOI and SI-SNR. Its UTMOS
($3.93$--$4.23$) and SQMOS ($4.24$--$4.32$) are comparable to those of
Noise~$+$~UniSE ($4.12$ and $4.30$). It preserves content best, with a WER of
$2.43$--$2.62$\,\% and a speaker similarity of $0.986$--$0.989$, against at
least $3.96$\,\% and at most $0.977$ for the other attacks.

\subsection{Generalisation to Unseen Corpora}
\label{sec:exp:corpus}
Table~\ref{tab:general} applies LatentAttack, trained on LibriTTS, to VCTK,
Expresso, AISHELL-3 and Common Voice ja without retraining or fine-tuning. Of
the 28 pairs of scheme and corpus, it removes 26 with Mimi, 26 with Fish~S2, 20
with Qwen-12Hz and 19 with MOSS. VoiceMark, AudioSeal and WavMark are removed in
every case (TPR $0.03$ or below), and NeuMark in every case but one. The
remaining cases concern AlignMark, Timbre and Perth. With Mimi and Fish~S2,
their TPR does not exceed $0.13$; with Qwen-12Hz and MOSS, it reaches $0.20$
and $0.39$.

\subsection{Ablation Study}
\label{sec:exp:data}
\begin{figure}[t]
\centering
\includegraphics[width=\columnwidth]{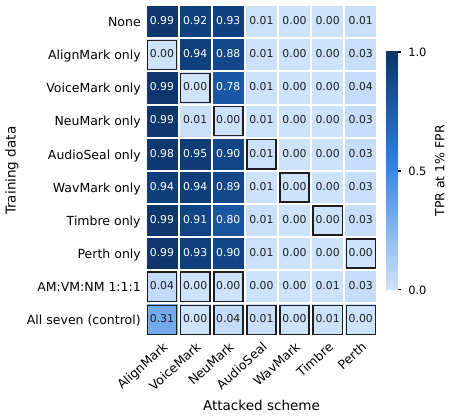}
\caption{TPR of LatentAttack~(Mimi) on LibriTTS with generators trained on different watermark pairs ($N=200$, $k=1.5$; outlined: schemes used in training). AM, VM and NM denote AlignMark, VoiceMark and NeuMark.}
\label{fig:cross}
\end{figure}

Figure~\ref{fig:cross} gives the TPR on LibriTTS against each of the seven
schemes (columns) for generators in the Mimi latent space trained on different
watermark pairs (rows).

Passing through Mimi alone (None) does not remove AlignMark, VoiceMark and
NeuMark (TPR $0.92$--$0.99$), but it removes AudioSeal, WavMark, Timbre and
Perth. A generator trained on AlignMark, VoiceMark or NeuMark pairs alone
removes the scheme it was trained on (TPR $0.00$), whereas training on
AudioSeal, WavMark, Timbre or Perth pairs brings no further gain.

\begin{figure*}[t]
\centering
\includegraphics[width=\textwidth]{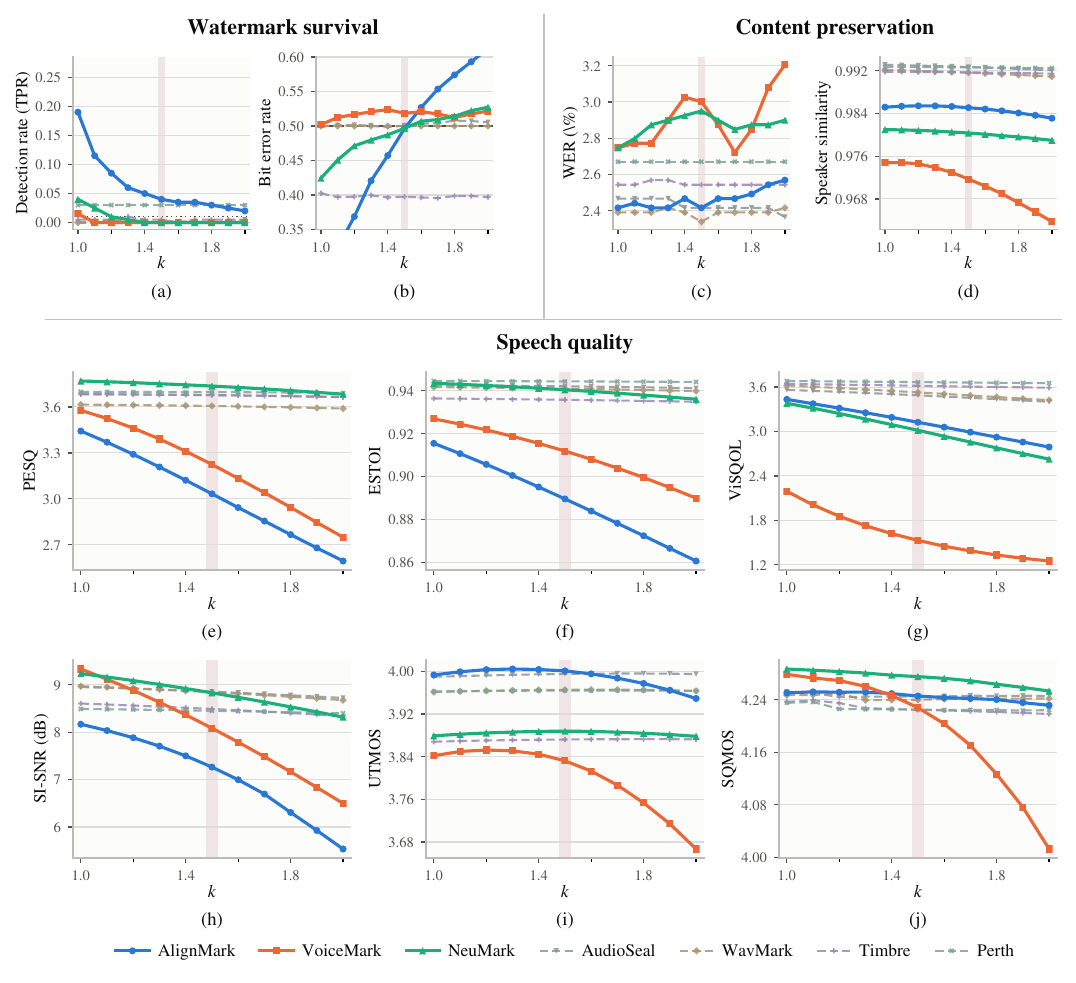}
\caption{Sensitivity to $k$ of LatentAttack~(Mimi) on LibriTTS ($N=200$; shaded:
$k=1.5$): (a)~TPR, (b)~BER, (c)~WER, (d)~speaker
similarity, (e)~PESQ, (f)~ESTOI, (g)~ViSQOL, (h)~SI-SNR, (i)~UTMOS and
(j)~SQMOS.}
\label{fig:kappa}
\end{figure*}

A generator trained on a mixture of AlignMark, VoiceMark and NeuMark pairs
removes all seven schemes, but training on all seven weakens the attack on
AlignMark (TPR $0.31$). We therefore train LatentAttack on the mixture of these
three schemes rather than on all seven.

\subsection{Sensitivity Analysis}
\label{sec:exp:k}
Figure~\ref{fig:kappa} sweeps $k$ from $1.0$ to $2.0$ in steps of $0.1$. Overall,
since LatentAttack is trained on pairs of AlignMark, VoiceMark and NeuMark,
these three schemes are sensitive to $k$, whereas the other four are hardly
affected by it.

\textbf{Watermark survival:} The TPR of AlignMark, VoiceMark and NeuMark
decreases as $k$ grows. VoiceMark and NeuMark are already removed at $k=1.0$,
whereas AlignMark depends most on $k$: its TPR falls from $0.19$ at $k=1.0$ to
$0.04$ at $k=1.5$ and changes little beyond.

\textbf{Speech quality:} The full-reference metrics (PESQ, ESTOI, ViSQOL and
SI-SNR) of AlignMark, VoiceMark and
NeuMark fall steadily as $k$ grows, since the output moves away from the
watermarked input they are measured against. The no-reference metrics (UTMOS and SQMOS)
change little up to $k=1.5$ and decline beyond it, fastest for VoiceMark.

\textbf{Content preservation:} Over the whole sweep, the WER rises with
fluctuations as $k$ grows, and the speaker similarity follows the same trend as
the speech quality.

\section{Discussion}
\label{sec:analysis}

\subsection{Implications for Watermark Design}
\label{sec:analysis:defense}
Our results suggest two directions for watermark design. First, neural
watermarking schemes are typically trained with an attack simulation layer,
which distorts the watermarked speech before it reaches the detector. Adding
LatentAttack to the attacks simulated in this layer may yield a watermark that
resists it. As LatentAttack operates in the latent space of a neural audio
codec, such training may also provide robustness to neural re-synthesis.
Second, LatentAttack relies on access to the embedder, from which the attacker
obtains pairs of clean and watermarked speech. A public embedder can
limit this access by making the embedding depend on a secret key held by the
provider. The attacker can then produce pairs only with other keys, which may
not reveal the residual embedded with the provider's key.

\subsection{Limitations}
\label{sec:analysis:limits}
LatentAttack is most effective against watermarks embedded in the latent
features of a neural encoder. For watermarks embedded in the waveform or its
time--frequency representation, the generator predicts almost no residual, so
the attack is only as effective as the codec alone: the TPR of Perth is $0.13$
after the MOSS round-trip and $0.16$ after LatentAttack~(MOSS).

\subsection{Ethics and Disclosure}
\label{sec:analysis:ethics}
This work supports more realistic robustness evaluation and stronger watermark
designs, but the attack could also be misused to defeat provenance tracking or
copyright protection. Following responsible disclosure practice, we notified the
authors of all seven evaluated schemes of this attack before publication, and we
will release the LatentAttack framework as open source to support future research.

\section{Conclusion}
\label{sec:conclusion}
This work proposes LatentAttack, a black-box framework that removes audio
watermarks in the latent space of a neural audio codec.
Unlike adversarial optimisation attacks, it does not require access to the detector and needs only pairs of clean and watermarked speech for training. Experiments
show that, in this black-box setting, LatentAttack removes seven publicly
released state-of-the-art watermarks, including those robust to neural
re-synthesis, while remaining highly competitive in
speech quality and content preservation. Its generalisation has been validated
on four neural audio codecs and on speech corpora in multiple languages. We
argue that future audio watermarks must be designed to withstand not only
signal-level distortions and neural re-synthesis but also removal attacks
trained specifically against the latent space in which they are embedded.

\bibliographystyle{IEEEtran}
\bibliography{refs}

\end{document}